\documentclass[%
 reprint,
 superscriptaddress,
 nofootinbib,
 amsmath,amssymb,
 aps,
 prapplied,
 floatfix,
]{revtex4-2}

\usepackage{float}
\usepackage{graphicx}
\usepackage{dcolumn}
\usepackage{bm}
\usepackage[dvipsnames]{xcolor}

\usepackage{hyperref}
\hypersetup{colorlinks = true,
            linkcolor = blue,
            urlcolor  = blue,
            citecolor = blue,
            anchorcolor = blue}

\begin{document}

\title{Predicting Microwave Surface Roughness Losses Using Bruggeman's Effective Medium Theory}

\author{Jacob Lindahl}
\affiliation{The Oskar Klein Centre, Department of Physics, Stockholm University, AlbaNova, SE-10691 Stockholm, Sweden}

\author{Jianyang Qi}
\affiliation{The Oskar Klein Centre, Department of Physics, Stockholm University, AlbaNova, SE-10691 Stockholm, Sweden}

\author{Gagandeep Kaur}
\affiliation{The Oskar Klein Centre, Department of Physics, Stockholm University, AlbaNova, SE-10691 Stockholm, Sweden}

\author{Junu Jeong}
\email{jun-woo.jeoung@fysik.su.se}
\affiliation{The Oskar Klein Centre, Department of Physics, Stockholm University, AlbaNova, SE-10691 Stockholm, Sweden}

\date{\today}

\begin{abstract}
Conductor loss due to microscopic surface roughness significantly degrades the performance of high-$Q$ microwave cavities, particularly at cryogenic temperatures where the skin depth becomes comparable to the roughness scale.
We present a predictive electromagnetic model based on Bruggeman's effective medium theory (Bruggeman EMT) that generalizes classical gradient models by accounting for local depolarization within the rough interface.
By mapping the surface height profile onto a stratified medium with a depth-dependent effective conductivity, the model captures the enhanced surface impedance across the transition layer.
We benchmark this framework experimentally using a 15-GHz sapphire-loaded cavity with copper end-plates spanning submicron root-mean-square roughness values at both $300~\mathrm{K}$ and $4~\mathrm{K}$.
The measured microwave losses agree closely with Bruggeman EMT predictions without adjustable empirical fitting parameters.
Additionally, we derive analytical approximations and tolerance bounds for surface roughness in high-conductivity resonators, providing practical design criteria for cavity fabrication in quantum sensing and precision metrology.
\end{abstract}

\maketitle

\section{Introduction}
\label{sec:intro}

High-quality-factor microwave resonators are essential components in quantum information processing~\cite{Blais:PRA:2004,Krasnok:APR:2024}, precision frequency metrology~\cite{Mo:RSI:2007,Sharma:SAB:2018,Jha:IEEE:2019,Ramella:IEEE:2021}, and fundamental physics searches, particularly dark matter axion haloscopes~\cite{Sikivie:PRL:1983,ADMX:PRL:2025,HAYSTAC:PRL:2025,DMAG:PRL:2026,ALPHA:PRD:2026}.
In these systems, internal dissipation is dominated by dielectric losses and conductor surface resistance.
While dielectric losses can be minimized by using high-purity single crystals such as sapphire, conductor losses are governed by screening currents confined within a shallow skin depth.
At microwave frequencies and cryogenic temperatures, the effective skin depth shrinks to hundreds of nanometers.
When microscopic surface roughness becomes comparable to or exceeds this scale, it perturbs the surface currents and local electromagnetic fields, increasing resistive dissipation beyond smooth-surface predictions~\cite{Morgan:JAP:1949,Hammerstad:IEEE:1980}.

To account for this roughness-induced degradation, phenomenological and topological models---such as the Hammerstad~\cite{Hammerstad:IEEE:1980} and Huray snowball~\cite{Huray:IEEE:2007,Huray:DC2010:2010} formulations---have been widely applied to transmission lines and planar waveguides (see Ref.~\cite{Chen:IEEE:2025} for a comprehensive review).
However, these models rely on idealized geometries or empirical tuning parameters, restricting their predictive range.
A more physical approach is the gradient model~\cite{Gold:IEEE:2017}, which treats the interface as an inhomogeneous transition layer where the effective electrical conductivity $\sigma(z)$ varies along the depth coordinate $z$.
Standard implementations scale $\sigma(z)$ linearly by the cumulative distribution function (CDF) of the surface height profile~\cite{Gold:EuMC:2012}.
While intuitive, this linear scaling neglects local depolarization effects arising from the microscopic surface geometry.

In this paper, we present a theoretical framework based on Bruggeman's effective medium theory (Bruggeman EMT)~\cite{Bruggeman:1935,Landauer:AIP:1978} that directly determines the conductivity profile of the transition layer.
By modeling the rough interface as a stratified mixture of metal and the adjacent dielectric (or vacuum), we evaluate the local effective permittivity and conductivity using the Bruggeman formula.
This formulation establishes a direct physical link between the effective conductivity profile and the surface height CDF.
Integrating the resulting inhomogeneous profile yields the effective surface impedance without heuristic adjustments, giving the surface resistance as a function of the ratio between the root-mean-square (RMS) surface roughness and the effective skin depth.

We experimentally test this model using a 15-GHz sapphire-loaded cylindrical resonator with interchangeable copper (ECu-58) end-plates spanning submicron RMS roughness values, evaluated at 300~K and 4~K.
Cooling to 4~K increases the effective copper conductivity by nearly an order of magnitude (after accounting for the anomalous skin effect~\cite{Reuter:RSL:1948,Chambers:RSL:1952}), compressing the skin depth deep into the submicron regime and magnifying the impact of surface roughness.
The Bruggeman EMT framework agrees with the measured quality-factor degradation across both temperatures within experimental uncertainties.
We also identify the roughness threshold below which further surface polishing yields no measurable quality-factor improvement, providing practical fabrication tolerances for high-frequency cavities.

This paper is organized as follows.
Section~\ref{sec:models} reviews traditional roughness corrections and existing gradient models.
Section~\ref{sec:ours} details the Bruggeman EMT framework, clarifies its relationship to CDF-based scaling, and evaluates the resulting increase in surface resistance.
Section~\ref{sec:exp} describes the 15-GHz sapphire-loaded cavity experiment and presents the benchmark results.
Finally, Sec.~\ref{sec:discussion} discusses the experimental results and establishes the surface-roughness threshold, and Sec.~\ref{sec:conclusion} concludes the paper.

\section{Conventional Surface Roughness Models}
\label{sec:models}

\begin{figure}
    \centering
    \includegraphics[width=\linewidth]{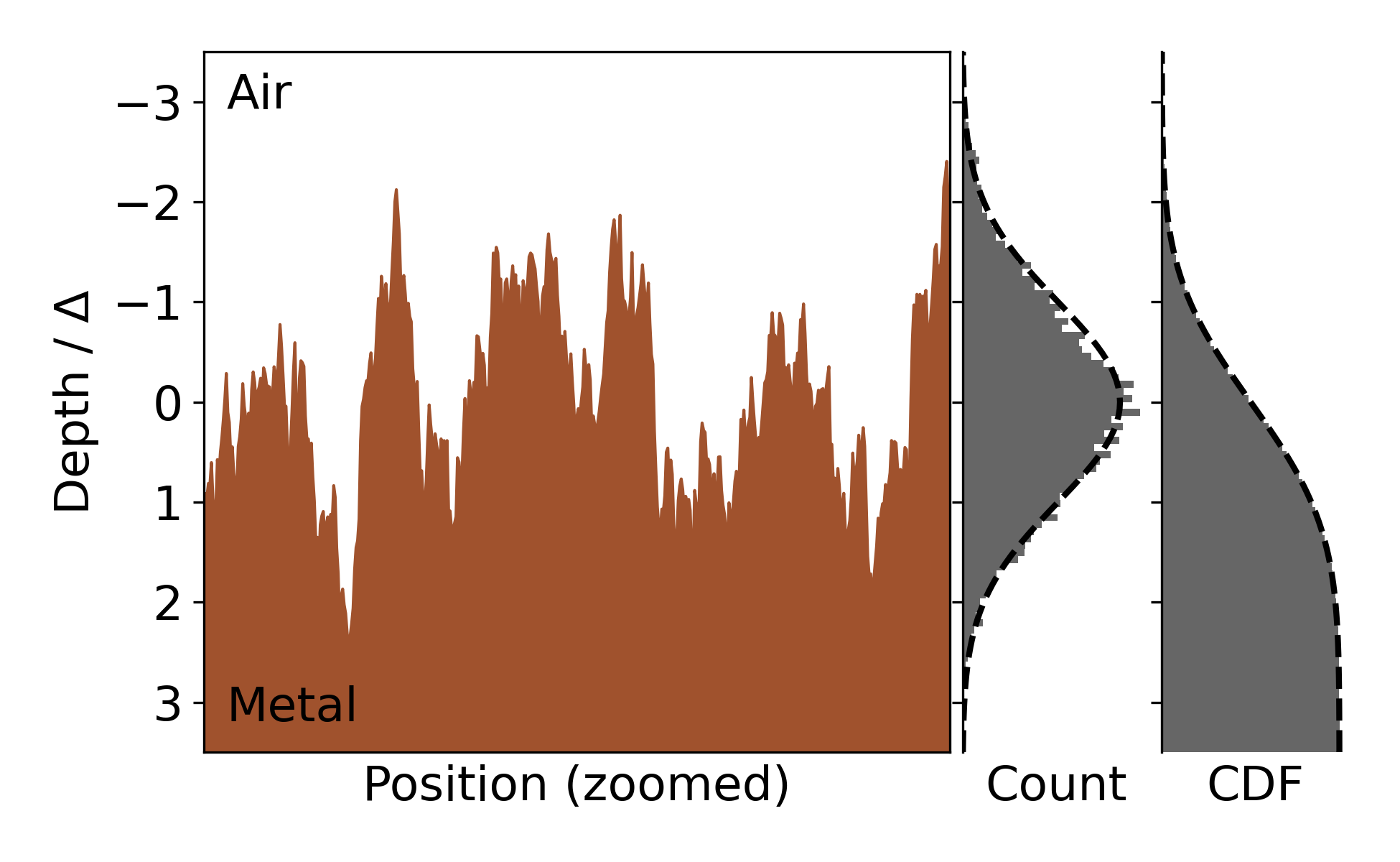}
    \caption{Conceptual representation of a rough surface and the corresponding gradient model.
    (Left) Simulated surface profile of the air--metal interface, with the depth normalized by the RMS surface roughness $\Delta$.
    (Center) Height distribution and (right) cumulative distribution function along the transition depth.}
    \label{fig:model}
\end{figure}

Numerous models have been proposed to characterize surface roughness losses.
Topological models explicitly represent roughness as discrete surface features, ranging from periodic grooves and hemispheres to stacked spheres, to evaluate their electromagnetic impact~\cite{Morgan:JAP:1949,Hall:IEEE:2007,Huray:IEEE:2007,Huray:DC2010:2010}.
Conversely, phenomenological models fit empirical expressions to numerical or experimental data, typically relating the RMS roughness $\Delta$ and skin depth $\delta$ to a correction factor $K = R_{s} / R_{0}$, defined as the rough-to-smooth surface resistance (or power-loss) ratio~\cite{Chen:IEEE:2025,Hammerstad:IEEE:1980,Groiss:IEEE:1996,Shlepnev:DesignCon:2012,Lukic:IEEE:2007}.
The Hammerstad model~\cite{Hammerstad:IEEE:1980} employs an arctangent fit, serving as the foundation for many subsequent formulations.
Widely used RMS-dependent phenomenological models are summarized in Table~\ref{table:phenom}.

The gradient model~\cite{Gold:EuMC:2012,Gold:EuMC:2016,Gold:IEEE:2017,Gold:AdvRadiSci:2019} describes the macroscopic effect of surface roughness on electromagnetic fields.
Provided the wavelength and macroscopic surface dimensions are much larger than the roughness scale, individual surface features can be treated as a microscopic perturbation.
Consequently, the field interacts with an effective planar interface rather than discrete asperities.
The transition into the conductor along the inward surface normal $z$ is modeled continuously via a position-dependent conductivity $\sigma(z)$ proportional to the cumulative distribution function $\mathrm{CDF}(z)$ of the surface height profile, representing the local probability of encountering conducting material~\cite{Gold:IEEE:2017}:
\begin{equation}
    \sigma(z) = \sigma_0 \, \mathrm{CDF}(z),
\end{equation}
where $\sigma_0$ is the bulk conductivity of the conductor.
Surface height profiles measured by profilometry typically follow a Gaussian distribution, as illustrated in Fig.~\ref{fig:model}.
Assuming the RMS roughness $\Delta$ represents the standard deviation of this distribution, $\mathrm{CDF}(z)$ is given by
\begin{equation}
\label{eqn:CDF}
\begin{split}
    \mathrm{CDF}(z) & = \frac{1}{\Delta\sqrt{2\pi}} \int_{-\infty}^{z} e^{-u^2/(2\Delta^2)}\,du \\
    & = \frac{1}{2}\left[ 1 + \mathrm{erf}\!\left(\frac{z}{\sqrt{2}\Delta}\right) \right],
\end{split}
\end{equation}
where $\mathrm{erf}$ is the error function.
This model is widely used for analyzing conductor losses and phase delays in waveguides and has been implemented in commercial simulation software such as CST Studio Suite~\cite{Lomakin:IEEE:2017,Lomakin:IEEE:2018}.

While the gradient model effectively captures key macroscopic trends by treating the rough interface as a graded medium, linearly scaling $\sigma(z)$ with the $\mathrm{CDF}$ serves as a phenomenological approximation.
Much like the arctangent formulation in Hammerstad's model, this linear mixing rule simplifies the underlying electromagnetic boundary conditions by omitting local depolarization effects.
Nevertheless, representing surface roughness as a spatially varying effective medium remains a physically intuitive framework.
Integrating the gradient model with formal effective medium theory therefore offers a natural extension to account for inclusion geometry and surface topography.

\begin{table}[t]
\caption{\label{table:phenom} Summary of phenomenological surface roughness models and their corresponding equations, where $\xi = \Delta / \delta$ and $\mathrm{RF}$ denotes the roughness factor in Shlepnev's model.}
\begin{ruledtabular}
\begin{tabular}{l l}
Model & $K = R_{s} / R_{0}$ \\
\colrule
\noalign{\vspace{1ex}}
Hammerstad~\cite{Hammerstad:IEEE:1980} & $\displaystyle 1 + \frac{2}{\pi}\tan^{-1}\!\left(1.4 \xi^2 \right)$ \\[3ex]
Groiss~\cite{Groiss:IEEE:1996}     & $\displaystyle 1 + \exp\!\left[-\left(\frac{1}{2 \xi}\right)^{1.6}\right]$ \\[3ex]
Shlepnev~\cite{Shlepnev:DesignCon:2012}   & $\displaystyle 1 + \left[\frac{2}{\pi}\tan^{-1}\!\left(1.4 \xi^2 \right)\right](\mathrm{RF}-1)$ \\[3ex]
Luki\'{c}~\cite{Lukic:IEEE:2007}      & $\displaystyle 1 + \frac{2}{\pi}\tan^{-1}\!\left[\xi^2 \left(0.094\xi^2 - 0.74\xi + 1.87\right)\right]$ \\[2ex]
\end{tabular}
\end{ruledtabular}
\end{table}

\section{Bruggeman--Gradient Surface Model}
\label{sec:ours}

Effective medium theory aims to describe the macroscopic physical properties of composite materials---such as metallic nanoparticles suspended in a dielectric host or multiphase fluid mixtures---where explicitly simulating all microscopic particles and their interactions is computationally prohibitive.
By treating the constituent phases collectively, the theory averages their individual responses into a homogeneous effective medium that captures the bulk electromagnetic behavior of the composite.
Numerous such formulations have been developed to model different composite geometries, many of which are reviewed in Ref.~\cite{Choy:EMT}.

The most widely known of these models is the Bruggeman formulation~\cite{Bruggeman:1935}.
In this approach, multiple constituents with complex conductivities $\Sigma_i$ and volume fractions $f_i$ are treated as being embedded within an effective background medium of complex conductivity $\Sigma_{\mathrm{eff}}$, defined as
\begin{equation}
    \Sigma_{\mathrm{eff}} = \sigma_{\mathrm{eff}} + i \omega \varepsilon_{\mathrm{eff}},
\end{equation}
where $\omega$ is the angular frequency, and $\sigma_{\mathrm{eff}}$ and $\varepsilon_{\mathrm{eff}}$ denote the effective conductivity and effective permittivity, respectively.
The Bruggeman model considers a single representative inclusion of each constituent and enforces the self-consistency condition that the net flux perturbation vanishes when averaged over all constituents~\cite{Bruggeman:1935,Landauer:AIP:1978}.
Applying this condition yields the generalized Bruggeman formula (reviewed in Appendix~\ref{apdx:CEMT}):
\begin{equation}
\label{eq:Bruggeman}
    \sum_{i} f_{i} \left( \frac{\Sigma_{i} - \Sigma_{\mathrm{eff}}}{\Sigma_{i} + (1/L - 1)\Sigma_{\mathrm{eff}}} \right) = 0,
\end{equation}
where $L$ is the depolarization factor determined by the geometry of the inclusion.
Specifically, $L = 0$ represents continuous laminations, $L = 1/3$ represents 3D isotropic asperities without preferential orientation, and $L = 1/2$ describes 2D in-plane isotropic peaks anchored to the substrate.

Modeling a rough metallic boundary as a two-phase mixture of metal ($\Sigma_{\mathrm{metal}} = \sigma_0 + i \omega \varepsilon_0$, where $\varepsilon_0$ is the vacuum permittivity) and insulating air ($\Sigma_{\mathrm{air}} = i \omega \varepsilon_0$) with volume fractions $f_{\mathrm{metal}} = \mathrm{CDF}(z)$ and $f_{\mathrm{air}} = 1 - f_{\mathrm{metal}}$, the Bruggeman formula yields the depth-dependent effective conductivity and permittivity (see Appendix~\ref{apdx:CEMT}).
The resulting effective conductivity simplifies to
\begin{equation}
    \sigma_{\mathrm{eff}}(z) = \frac{\sigma_{0}}{2} \frac{\mathrm{CDF}(z) - L + \left| \mathrm{CDF}(z) - L \right|}{1 - L}.
\end{equation}

In the limit $L \to 0$, $\sigma_{\mathrm{eff}}^{L \to 0}(z) = \sigma_0 \, \mathrm{CDF}(z)$, recovering the ordinary gradient model.
For $L \neq 0$, the effective conductivity exhibits a percolation threshold at $\mathrm{CDF}(z) = L$, remaining zero for $\mathrm{CDF}(z) < L$ and increasing linearly above this threshold.

\begin{figure}
    \centering
    \includegraphics[width=\linewidth]{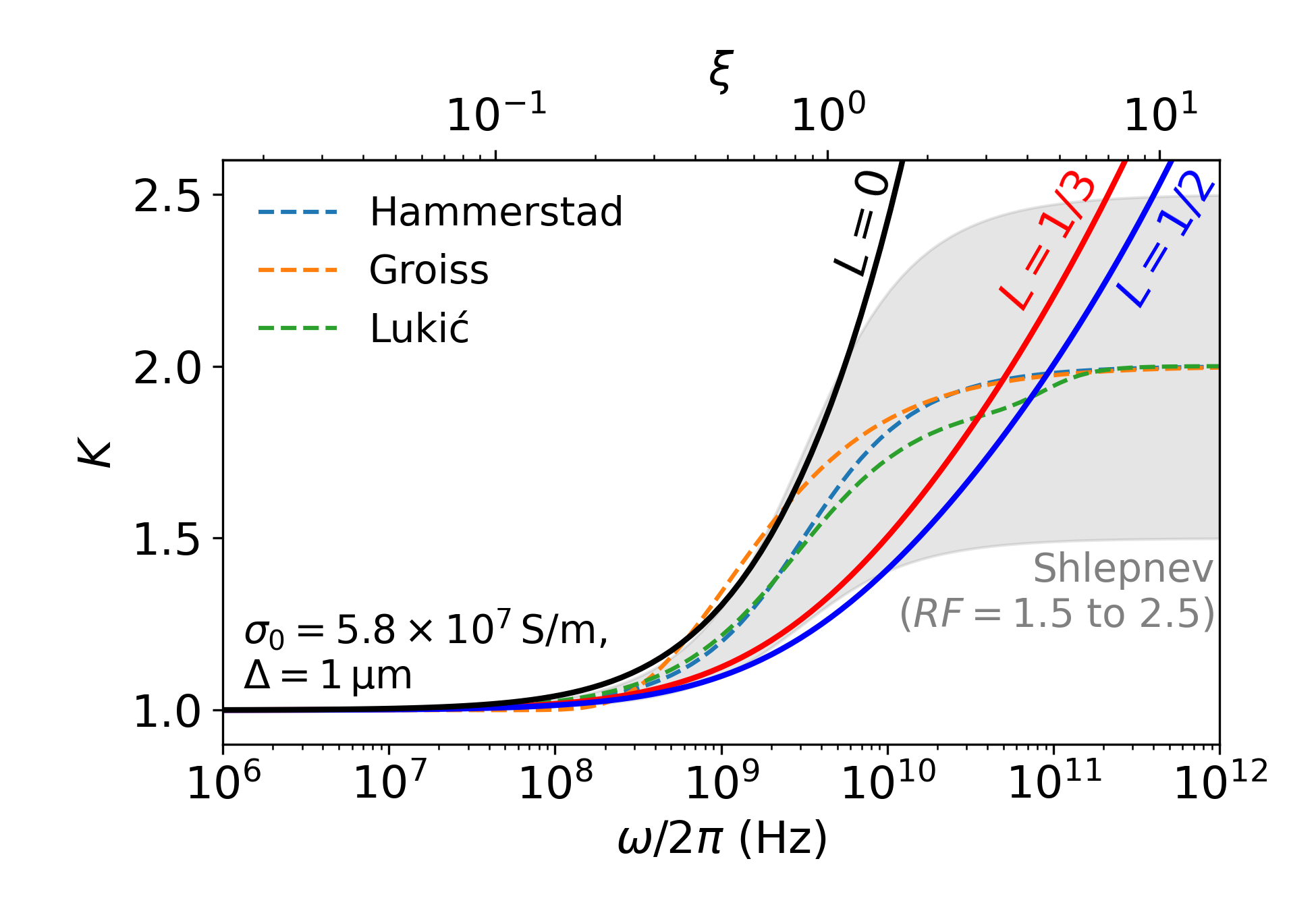}
    \caption{Comparison of the calculated correction factor $K$ as a function of angular frequency for different depolarization values and the phenomenological models in Table~\ref{table:phenom}.
    An RMS surface roughness of $\Delta = 1~\mu\mathrm{m}$ and a bulk conductivity of $\sigma_0 = 5.8 \times 10^7~\mathrm{S/m}$ were assumed.}
    \label{fig:Rs_over_R0}
\end{figure}

The surface impedance is defined as the ratio of the tangential electric field component $E_x$ to the orthogonal magnetic field component $H_y$,
\begin{equation}
    Z(z) = \frac{E_x(z)}{H_y(z)} = R(z) + iX(z),
\end{equation}
where $z$ is the depth coordinate, and $R(z)$ and $X(z)$ are the depth-dependent surface resistance and reactance, respectively.
Across an isotropic interface, the tangential field components vary along the depth coordinate according to Maxwell's equations:
\begin{equation}
\begin{split}
    \frac{dE_{x}}{dz} &= -i \omega \mu_{0} H_{y}, \\
    \frac{dH_{y}}{dz} &= -\left(\sigma_{\mathrm{eff}}(z) + i \omega \varepsilon_{\mathrm{eff}}(z)\right) E_{x}.
\end{split}
\end{equation}
Here $\mu_{0}$ is the vacuum permeability, and $\sigma_{\mathrm{eff}}(z)$ and $\varepsilon_{\mathrm{eff}}(z)$ are the depth-dependent effective conductivity and the effective permittivity from Bruggeman EMT, respectively.
Differentiating the surface impedance with respect to $z$ yields the Riccati equation
\begin{equation}
\label{eq:Riccati}
\begin{split}
    \frac{dZ}{dz} &= \frac{1}{H_{y}}\frac{dE_{x}}{dz} - \frac{E_{x}}{H_{y}^{2}}\frac{dH_{y}}{dz} \\
    &= -i \omega \mu_{0} + \left(\sigma_{\mathrm{eff}}(z) + i \omega \varepsilon_{\mathrm{eff}}(z)\right) Z^{2} \\
    &\approx -i \omega \mu_{0} + \sigma_{\mathrm{eff}}(z) Z^{2},
\end{split}
\end{equation}
where the displacement current term $i\omega\varepsilon_{\mathrm{eff}}(z)Z^2$ is neglected under the condition $\varepsilon_{\mathrm{eff}}(z)|Z|^2 \ll \mu_0$, which holds in the good-conductor regime.

\begin{table}[t]
\caption{\label{tab:fit} Fitted parameters of the blending function in Eq.~\eqref{eq:Ks} for different depolarization factors $L$.}
\begin{ruledtabular}
\begin{tabular}{c c c c c c}
$L$ & $A$ & $B$ & $p$ & $q$ & $r$ \\
\colrule
$0$ & $1.86$ & $1.16$ & $1.99$ & $0.91$ & $-1.40$ \\
$1/3$ & $0.92$ & $0.69$ & $2.00$ & $0.44$ & $-0.78$ \\
$1/2$ & $0.71$ & $0.58$ & $2.00$ & $0.45$ & $-0.78$ \\
\end{tabular}
\end{ruledtabular}
\end{table}

In the classical smooth-surface limit, the surface impedance takes the form
\begin{equation}
    Z_{0} = (1 + i) \sqrt{\frac{\omega \mu_{0}}{2 \sigma_{0}}} = R_{0} + iX_{0},
\end{equation}
with $X_0 = R_0$.
Deep within the bulk conductor ($z \to \infty$), the impedance converges to this classical value, imposing the boundary condition $Z(z \to \infty) \to Z_{0}$.
Integrating outward to the air side ($z \to -\infty$) yields the effective surface resistance $R_{s} = R(z \to -\infty)$, the effective surface reactance $X_s = X(z \to -\infty)$, and the corresponding roughness correction factor $K$.

For each depolarization factor, the numerical solution for $K$ can be parameterized by the blending form
\begin{equation}
\label{eq:Ks}
    K = 1 + \left[ \left(A \xi^{p}\right)^{r} + \left(B \xi^{q}\right)^{r} \right]^{1/r},
\end{equation}
where $\xi = \Delta/\delta$ is the normalized roughness, and $A$, $B$, $p$, $q$, and $r$ are fitting parameters.
The two terms inside the brackets capture the asymptotic scaling of $K - 1$ in the small- and large-$\xi$ regimes, respectively.
The fitted parameters for each depolarization factor are summarized in Table~\ref{tab:fit}.
A comparison between the numerical solution for $K$ and this analytical approximation is provided in Appendix~\ref{apdx:Riccati}.
Figure~\ref{fig:Rs_over_R0} compares $K$ across different depolarization factors and frequencies for an RMS roughness of $\Delta = 1~\mu\mathrm{m}$, alongside the phenomenological models listed in Table~\ref{table:phenom}.

The deviation in surface reactance relative to a smooth surface quantifies the roughness-induced phase delay, which can be interpreted physically as an effective shift in the electrical boundary position (or apparent device dimensions).

\section{Experimental Validation Using a Dielectric-Loaded Resonator}
\label{sec:exp}

\begin{figure}
    \centering
    \includegraphics[width=0.95\linewidth]{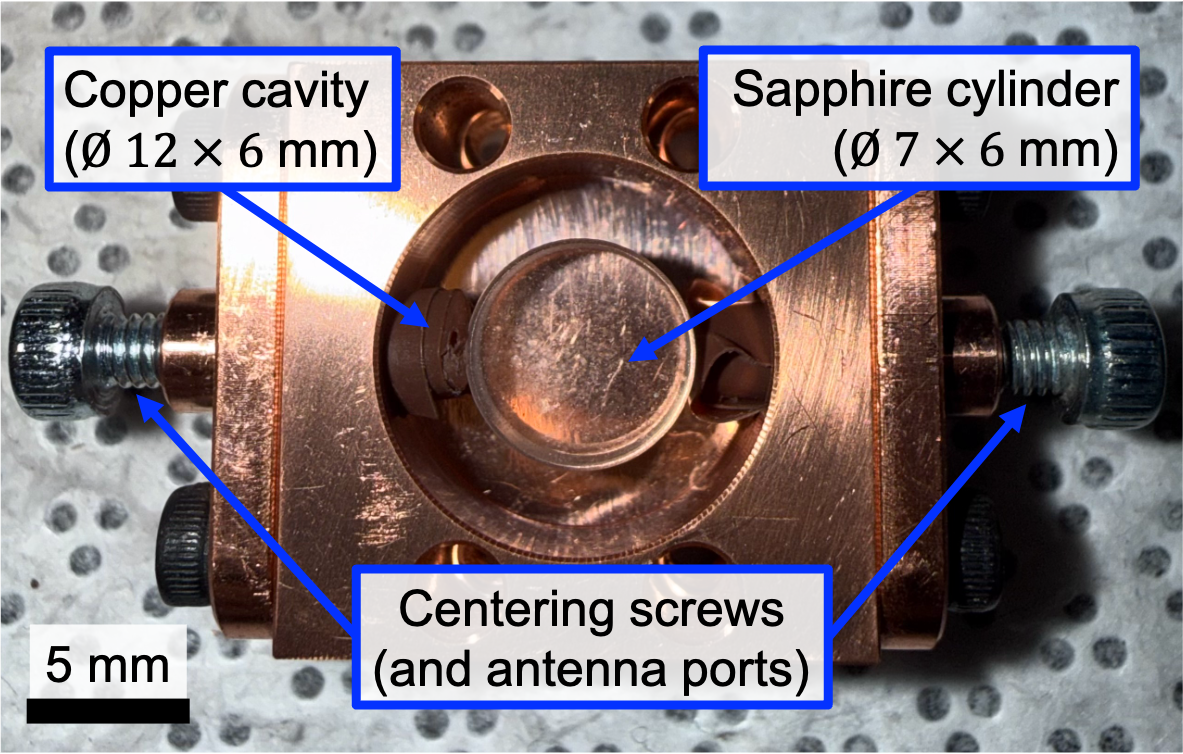} \\
    \includegraphics[width=\linewidth]{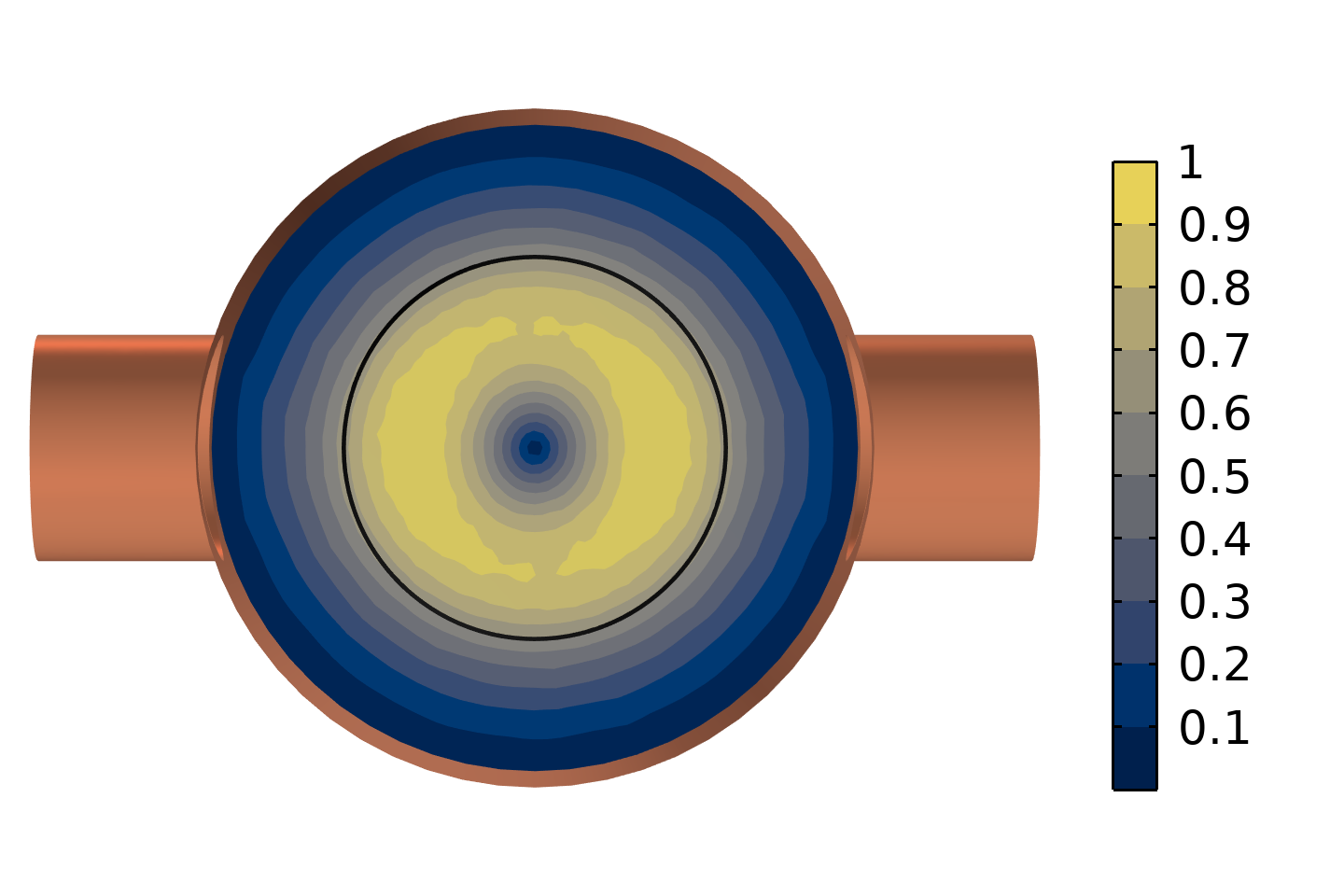}
    \caption{\label{fig:resonator}(Top) Photograph of the partially assembled dielectric-loaded resonator.
    (Bottom) Contour plot of the simulated normalized magnetic flux density for the TE$_{011}$ mode along the inner surface of the resonator end-plate, where the black circle indicates the boundary of the sapphire cylinder.}
\end{figure}

The effect of surface roughness on the surface resistance at 15~GHz was investigated using a cylindrical copper resonator loaded with a central sapphire cylinder.
The copper cavity has an inner radius of 6~mm and a height of 6~mm, while the coaxial sapphire cylinder has the same height (6~mm) and a radius of 3.5~mm.
A photograph of the partially assembled cavity is shown in Fig.~\ref{fig:resonator}.
With these dimensions, the $\mathrm{TE}_{011}$ mode resonates at 15~GHz.
A similar geometry was employed in Refs.~\cite{Mazierska:Dielectric_Resonator,Krkotic:SCT:2022,ahn2023thesis} to investigate the RF properties of end-plate materials.

The quality factor of the resonator is measured to evaluate the change in surface resistance on the end-plates.
The total quality factor $Q$ can be decomposed into its constituent loss mechanisms:
\begin{equation}
    \frac{1}{Q} = \sum_{i}\frac{R_{s}^{i}}{G_{i}} + \sum_{j} p_j \tan \delta_j + \frac{1}{Q_{\mathrm{rad}}} + \frac{1}{Q_{\mathrm{contact}}},
\end{equation}
where $R_{s}^{i}$ and $G_i$ are the surface resistance and geometric factor of each metallic surface $i$ (end-plates and cylindrical wall), $p_j$ and $\tan \delta_j$ are the electric energy filling factor and loss tangent of dielectric component $j$ (vacuum and sapphire), $1/Q_{\mathrm{rad}}$ accounts for radiative losses, and $1/Q_{\mathrm{contact}}$ represents contact resistance losses.
Because the electric field is confined within the sapphire dielectric and the induced surface currents flow purely in the azimuthal direction, contact losses across the end-plate joints are minimal and therefore neglected ($1/Q_{\mathrm{contact}} \approx 0$).
Analytic calculations of the filling factors and geometric factors for the investigated resonator are detailed in Appendix~\ref{apdx:resonator}.

Assuming all other loss contributions remain unchanged when swapping the end-plates, the roughness correction factor $K^{\mathrm{cap}}$ is extracted from the difference in inverse quality factor relative to a smooth reference ($Q_0$):
\begin{equation}
    \label{eq:Kcap}
    K^{\mathrm{cap}} = \frac{R_{s}^{\mathrm{cap}}(\Delta)}{R_{s,0}^{\mathrm{cap}}} = 1 + \left( \frac{1}{Q(\Delta)} - \frac{1}{Q_{0}}\right) \left( \frac{G_{\mathrm{cap}}}{R_{s,0}^{\mathrm{cap}}} \right),
\end{equation}
where $R_{s,0}^{\mathrm{cap}}$ is the smooth-surface resistance and $G_{\mathrm{cap}}$ is the combined geometric factor of the end-plates.

\begin{table}[t]
\caption{\label{tab:roughness_meas} Summary of the measured RMS surface roughness $\Delta$ and standard deviation $\sigma_{\Delta}$ for the 15 copper end-plate pairs, ordered by increasing $\Delta$.}
\begin{ruledtabular}
\begin{tabular}{l r r l r r}
Pair ID & $\Delta$ (nm) & $\sigma_{\Delta}$ (nm) & Pair ID & $\Delta$ (nm) & $\sigma_{\Delta}$ (nm) \\
\colrule
XM29 &  21 &  4 & XM2  & 196 & 46 \\
XM28 &  39 & 11 & XM13 & 216 & 58 \\
XM26 &  42 & 20 & XM7  & 262 & 31 \\
XM22 &  63 & 17 & XM6  & 286 & 21 \\
XM21 &  84 & 14 & XM11 & 402 & 71 \\
XM24 &  94 & 14 & XM8  & 458 & 94 \\
XM4  & 139 & 19 & XM10 & 508 & 73 \\
XM3  & 161 & 32 &      &     &    \\
\end{tabular}
\end{ruledtabular}
\end{table}

Fifteen copper end-plate pairs spanning the submicron roughness regime were prepared using varying degrees of mechanical polishing.
Surface roughness was characterized using a Tencor P-7 stylus profilometer, measuring the RMS roughness $\Delta$ along six scan directions on each end-plate.
Specifically, two scans were performed offset by $0.5~\mathrm{mm}$ from the center parallel to the antenna port axis, followed by two orthogonal scans and two diagonal scans across each end-plate surface.
For each end-plate, the mean RMS roughness and its standard deviation were calculated across the six scans; the values from both end-plates were then averaged, with their uncertainties combined in quadrature, to obtain a single representative RMS roughness for the pair.
The measurement results are summarized in Table~\ref{tab:roughness_meas}.

The $S$-parameters were measured using a Rohde \& Schwarz ZNA vector network analyzer.
The resulting transmission spectra were fitted to extract the resonance frequency and the loaded quality factor of the $\mathrm{TE}_{011}$ mode.
The two loop antennas were deliberately configured for weak coupling such that the loaded quality factor closely approximates the unloaded quality factor.

\begin{figure}[t]
    \centering
    \includegraphics[width=\linewidth]{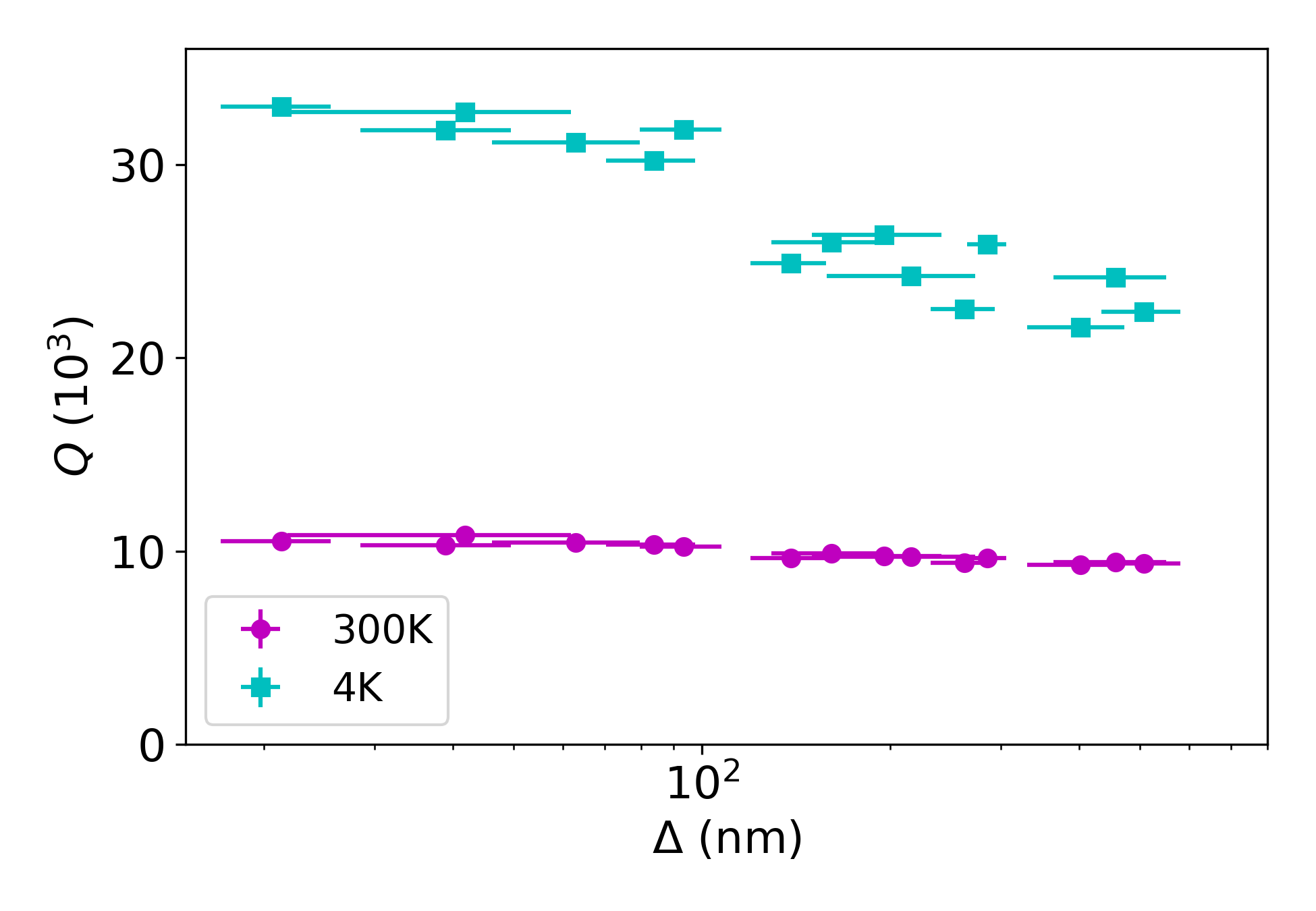} \\
    \includegraphics[width=\linewidth]{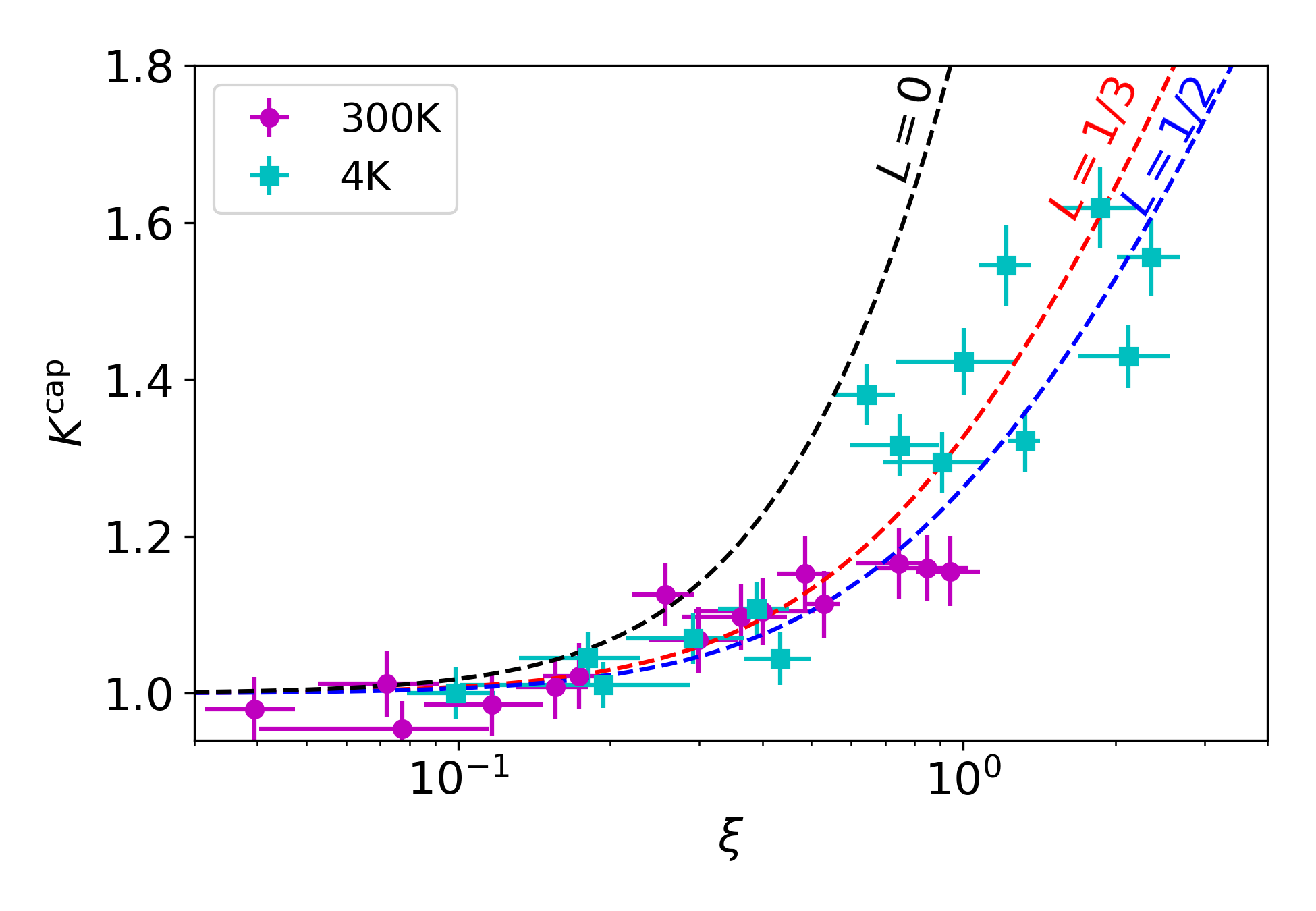}
    \caption{(Top) Measured unloaded quality factor $Q$ as a function of RMS surface roughness $\Delta$ at room and cryogenic temperatures.
    (Bottom) Measured roughness correction factor $K^{\mathrm{cap}}$ as a function of normalized roughness $\xi$, compared with Bruggeman--Gradient model predictions for different depolarization factors $L$.
    The magenta and cyan markers represent the room-temperature (300~K) and cryogenic (4~K) measurements, respectively.}
    \label{fig:results}
\end{figure}

The measurement results are summarized in Fig.~\ref{fig:results}.
The upper panel shows the measured quality factors at both room temperature (300~K) and cryogenic temperature (4~K).
In the lower panel, the measured quality factors are converted into the roughness correction factor $K^{\mathrm{cap}}$ using Eq.~\eqref{eq:Kcap}, while the measured RMS roughness values are normalized to the estimated skin depth.
The model predictions for $L = 1/3$ and $L = 1/2$ closely follow the experimental trends across both temperature regimes.
In contrast, the ordinary gradient model ($L = 0$) diverges from the measurements at larger $\xi$, significantly overestimating the surface resistance.
For $\xi < 0.1$, the measured surface resistance plateaus toward the smooth-surface limit.

The horizontal error bars reflect the combined standard deviation of the profilometer roughness measurements ($\sigma_{\Delta}$) for the upper panel, and the propagated uncertainty in $\xi$ (including the skin-depth uncertainty) for the lower panel.
The vertical uncertainty of the measured correction factor arises from (1) the determination of the quality factors $Q(\Delta)$ from repeated measurements and $Q_{0}$ from the lowest-roughness end-plate pair, (2) the simulated geometric factor $G_{\mathrm{cap}}$ ($493~\Omega$), and (3) the extracted reference surface resistance $R_{s,0}^{\mathrm{cap}}$.
Specifically, $R_{s,0}^{\mathrm{cap}}$ at room temperature was calculated from the known electrical conductivity of copper ($5.8\text{--}6.0 \times 10^{7}~\mathrm{S/m}$), whereas at cryogenic temperatures it was extracted directly from the measured $Q_{0}$, since the dielectric loss of sapphire is negligible at $4~\mathrm{K}$.
Four sapphire cylinders were measured in parallel, with $Q_{0}$ determined independently for each cylinder.
Variations in $Q_{0}$ across repeated assemblies were incorporated into the systematic uncertainty of the measured quality factors.

The sidewall contribution was accounted for by measuring the sidewall roughness separately.
The measured sidewall roughness is $\Delta_{\mathrm{wall}} = 104 \pm 11~\mathrm{nm}$.
Given the geometric-factor ratio between the end-plates and the sidewall ($G_{\mathrm{cap}}/G_{\mathrm{wall}} \approx 0.1$), this introduces a correction to the $K$ factor of approximately $0.3\%$ at room temperature and $1.3\%$ at cryogenic temperatures.

\section{Discussion}
\label{sec:discussion}

This study demonstrates that microwave surface losses can be predicted directly from the ratio of the RMS surface roughness to the bulk skin depth.
By employing the $\mathrm{TE}_{011}$ mode in a sapphire-loaded resonator, surface currents flow purely in the azimuthal direction, suppressing contact resistance across the end-plate seams.
Consequently, the measured excess losses isolate the intrinsic roughness contribution of the end-plate surfaces without significant distortion from joint losses, yielding lower loss increments than those predicted by existing models.

At cryogenic temperatures, copper enters the anomalous skin-effect regime.
Even in this regime, the scaling trend of $K$ remains unchanged, and the smooth-surface reference $Q_{0}$ can still be applied directly without additional non-local corrections despite the much higher bulk DC conductivity, provided $\delta$ is taken as the effective anomalous skin depth.
This indicates that explicit modifications to the Bruggeman--Gradient model for the anomalous skin effect have minimal impact on the normalized roughness behavior, making the model applicable across wide frequency and temperature ranges.

\begin{table}[t]
\caption{\label{tab:threshold} Normalized threshold surface roughness $\xi_{\mathrm{threshold}} = \Delta/\delta$ corresponding to $5\%$ ($K = 1.05$) and $10\%$ ($K = 1.10$) excess surface resistance for different depolarization factors $L$.}
\begin{ruledtabular}
\begin{tabular}{l c c c c c c}
 & \multicolumn{3}{c}{$K = 1.05$} & \multicolumn{3}{c}{$K = 1.10$} \\
$L$ & $1/2$ & $1/3$ & $0$ & $1/2$ & $1/3$ & $0$ \\
\colrule
$\xi_{\mathrm{threshold}}$ & 0.31 & 0.27 & 0.17 & 0.48 & 0.41 & 0.25 \\
\end{tabular}
\end{ruledtabular}
\end{table}

The threshold surface roughness can be calculated from Eq.~\eqref{eq:Ks}.
The normalized roughness thresholds $\xi_{\mathrm{threshold}}$ yielding $K = 1.05$ ($5\%$ excess loss) and $K = 1.10$ ($10\%$ excess loss) are listed in Table~\ref{tab:threshold}.
For realistic surface geometries ($L = 1/3$ to $1/2$), this implies that an RMS surface roughness of roughly one-fourth to one-half of the skin depth is sufficient to induce a 5--10\% increase in surface resistance.

\section{Conclusion}
\label{sec:conclusion}
In this work, we have presented the Bruggeman--Gradient model to predict microwave surface losses induced by surface roughness.
By modeling the rough metal--air interface as a depth-dependent effective medium and solving the resulting surface impedance Riccati equation, we derived an approximate expression for the roughness correction factor $K$ governed by a single normalized parameter, $\xi$, representing the ratio of the RMS surface roughness to the bulk skin depth.

The theoretical predictions were experimentally validated at 15~GHz using a sapphire-loaded cylindrical cavity operating in the $\mathrm{TE}_{011}$ mode, which suppresses end-plate seam losses and isolates the intrinsic surface resistance of the copper end-plates.
At room temperature, the measured roughness correction factors closely follow the Bruggeman--Gradient model predictions for depolarization factors $L = 1/3$ and $L = 1/2$, whereas the standard gradient model ($L = 0$) overestimates excess losses at larger roughness values.
Cryogenic measurements at 4~K demonstrate that the scaling of $K(\xi)$ remains robust even when copper enters the anomalous skin-effect regime, indicating that the effective-medium approach remains broadly applicable across a wide range of frequencies and operating temperatures.

The derived formulation establishes practical threshold criteria for normalized surface roughness, providing quantitative surface-finish guidelines for the design and fabrication of future high-$Q$ microwave cavities.

\begin{acknowledgments}
This research is supported by the Knut and Alice Wallenberg Foundation, and the Swedish Research Council (VR) under Dnr.\ 2019-02337 ``Detecting Axion Dark Matter In The Sky And In The Lab'' (AxionDM).
The authors gratefully acknowledge valuable discussions within the ALPHA Collaboration.
Large language models were used to assist in editing this manuscript; all scientific results, analyses, and claims represent the original work of the authors.
\end{acknowledgments}

\appendix

\section{\label{apdx:CEMT}Bruggeman's Effective-Medium Theory}

In this section, we review the Bruggeman EMT~\cite{Bruggeman:1935,Landauer:AIP:1978} used to derive the effective conductivity presented in the main text.
We begin with the continuity equation for the charge and the current density,
\begin{equation}
    \nabla \cdot \mathbf{J} = -\partial_{t}\rho = - i \omega \varepsilon \nabla \cdot \mathbf{E} \quad \Rightarrow  \quad \nabla\cdot\left( \Sigma \mathbf{E} \right) = 0,
\end{equation}
where $\Sigma = \sigma + i \omega \varepsilon$ is the complex conductivity, which accounts for the displacement current.

Because the surface roughness features are much smaller than the microwave wavelength, the magnetic induction across a single topological protrusion is negligible.
This separation of scales places the system in the electro-quasistatic limit, where the local electric field is approximately irrotational ($\mathbf{E} \approx -\nabla \phi$).
Consequently, the continuity equation reduces to Laplace's equation for a complex potential: $\nabla \cdot (\Sigma \nabla \phi) = 0$.

To homogenize the rough surface, we consider a generalized ellipsoidal inclusion with complex conductivity $\Sigma_{i}$ embedded in an effective background medium $\Sigma_{\mathrm{eff}}$ under a uniform macroscopic field $\mathbf{E}_{0}$.
The internal field of the inclusion, $\mathbf{E}_{\mathrm{in}}$, is uniform but screened by the boundary condition: $\mathbf{E}_{\mathrm{in}} = \mathbf{E}_{0} - L (\mathbf{P}_{\Sigma} / \Sigma_{\mathrm{eff}})$.
Here, $\mathbf{P}_{\Sigma} = (\Sigma_{i} - \Sigma_{\mathrm{eff}}) \mathbf{E}_{\mathrm{in}}$ is the induced complex polarization, and $L$ is the depolarization factor dictated by the inclusion geometry.

Following Bruggeman EMT, we enforce the self-consistency condition that the net scattering of the macroscopic medium must vanish.
This requires the volume-averaged sum of the induced complex dipoles from all constituent phases to be zero ($\sum_{i} f_{i} \mathbf{P}_{\Sigma, i} = 0$, where $f_{i}$ is the volume fraction of the $i$th phase).
Solving for the scattering coefficients yields the generalized Bruggeman equation:
\begin{equation}
    \sum_{i} f_{i} \left( \frac{\Sigma_{i} - \Sigma_{\mathrm{eff}}}{\Sigma_{\mathrm{eff}} + L (\Sigma_{i} - \Sigma_{\mathrm{eff}})} \right) = 0.
\end{equation}
Dividing the numerator and denominator by $L$ gives Eq.~\eqref{eq:Bruggeman} from the main text.

For a rough surface characterized by isotropic, three-dimensional peaks and valleys, the structural features lack a preferential orientation.
This geometry is accurately modeled using spherical inclusions, which distribute the depolarization equally across all three spatial axes ($L=1/3$).
Substituting this factor into the generalized condition yields the standard 3D Bruggeman formula:
\begin{equation}
    \sum_{i} f_{i} \left( \frac{\Sigma_{i} - \Sigma_{\mathrm{eff}}}{\Sigma_{i} + 2 \Sigma_{\mathrm{eff}}} \right) = 0.
\end{equation}

\begin{figure}[t]
    \centering
    \includegraphics[width=\linewidth]{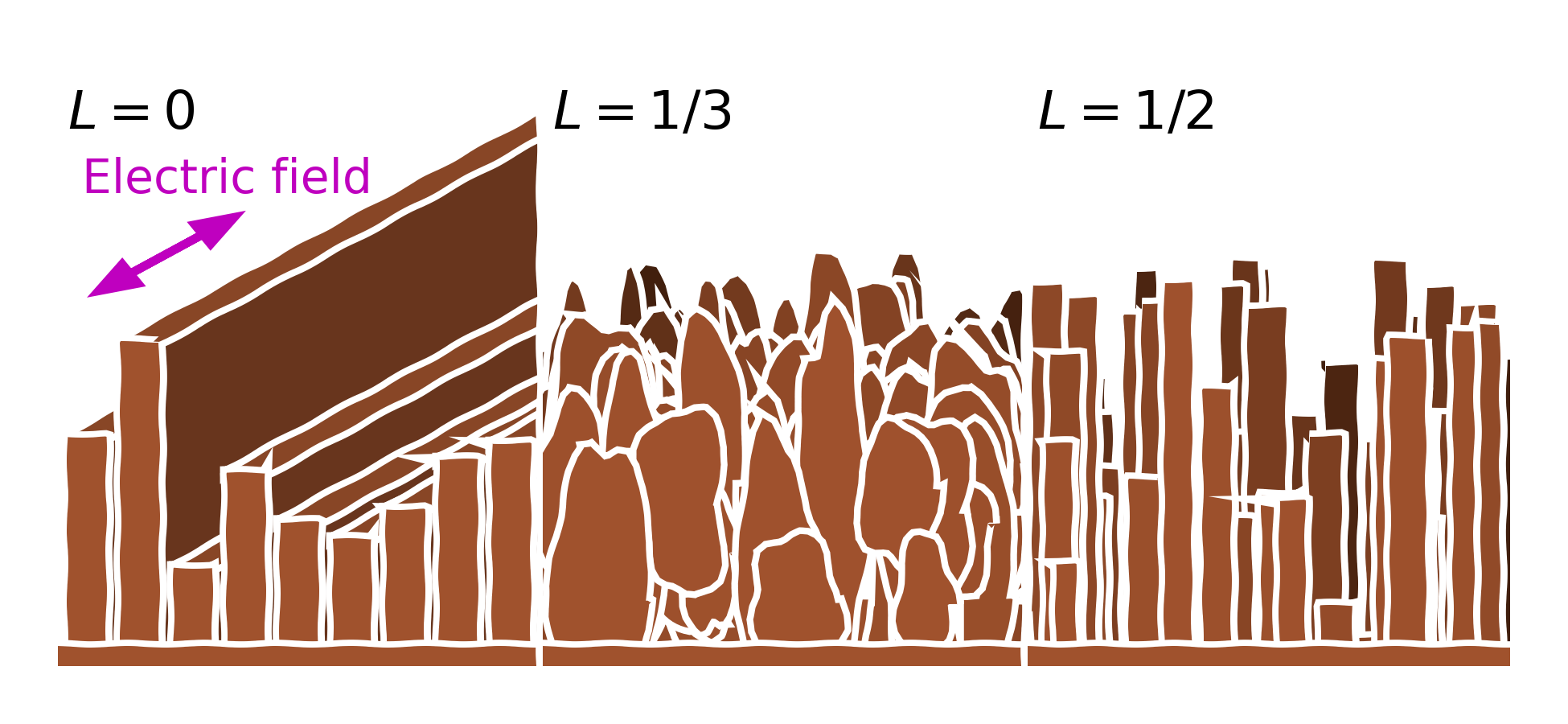}
    \caption{Schematic representation of the surface topologies corresponding to different depolarization factors, $L$.}
    \label{fig:surface_L}
\end{figure}

Alternatively, surface topography often consists of peaks anchored to the bulk substrate, introducing structural anisotropy along the depth axis.
Assuming the roughness remains isotropic within the surface plane, this elongated geometry corresponds to a depolarization factor of $L=1/2$.
Substituting this value yields the 2D Bruggeman formula.
Conversely, the geometric limit $L \to 0$ assumes continuous laminations, recovering the ordinary linear gradient model.
The surface topologies for each of these cases are illustrated in Fig.~\ref{fig:surface_L}.

By assuming a two-phase mixture of metallic peaks ($\Sigma_{\mathrm{metal}} = \sigma_0 + i\omega \varepsilon_0$) and insulating air voids ($\Sigma_{\mathrm{air}} = i\omega \varepsilon_0$), we can analytically solve the Bruggeman equation.
In the good-conductor regime ($\chi_0 \equiv \varepsilon_0\omega/\sigma_0 \ll 1$), the resulting effective conductivity and permittivity reduce to
\begin{equation}
\begin{split}
    \sigma_{\mathrm{eff}}(z) &= \frac{\sigma_{0}}{2} \frac{\mathrm{CDF}(z) - L + \left| \mathrm{CDF}(z) - L \right|}{1 - L}, \\
    \frac{\varepsilon_{\mathrm{eff}}(z)}{\varepsilon_{0}} &\approx \frac{1}{2(1 - L)}\left[ 1 - 2L + g(z, L, \chi_0) \right], \\
    g(z, L, \chi_0) &= \frac{1 + \mathrm{CDF}(z)(1 - 2L)/L}{\left| 1 - \mathrm{CDF}(z)/L \right| + \sqrt{2\chi_{0}(1/L - 1)}},
\end{split}
\end{equation}
where the effective permittivity exhibits a peak near $\mathrm{CDF}(z) \approx L$ with a maximum value of
\begin{equation}
    \frac{\varepsilon_{\mathrm{eff}}|_{\mathrm{max}}}{\varepsilon_{0}} \approx \sqrt{\frac{L/2 + \chi_{0}}{1 - L} \cdot \frac{1}{\chi_{0}}}.
\end{equation}

If the capacitive displacement current term ($i \omega \varepsilon$) is omitted from the complex conductivity, the model fails to capture the percolation transition.
Without the displacement current, solving Eq.~\eqref{eq:Bruggeman} below the threshold ($\mathrm{CDF}(z) < L$) yields a physically impossible negative effective conductivity.

\section{\label{apdx:Riccati}Numerical Solution of the Riccati Equation}

The depth-dependent Riccati equation given in Eq.~\eqref{eq:Riccati} can be solved via numerical integration.
Because the surface impedance deep inside the bulk conductor approaches the classical smooth-surface value $Z_{0}$, the boundary condition is imposed at $z \to \infty$ and the differential equation is integrated outward toward the air side ($z \to -\infty$).
At each depth $z$, the governing equation is evaluated using the depth-dependent effective conductivity $\sigma_{\mathrm{eff}}(z)$ and effective permittivity $\varepsilon_{\mathrm{eff}}(z)$ derived in the main text and Appendix~\ref{apdx:CEMT}.
We also verified that neglecting $\varepsilon_{\mathrm{eff}}(z)$ does not affect the final result.

\begin{figure}[t]
    \centering
    \includegraphics[width=\linewidth]{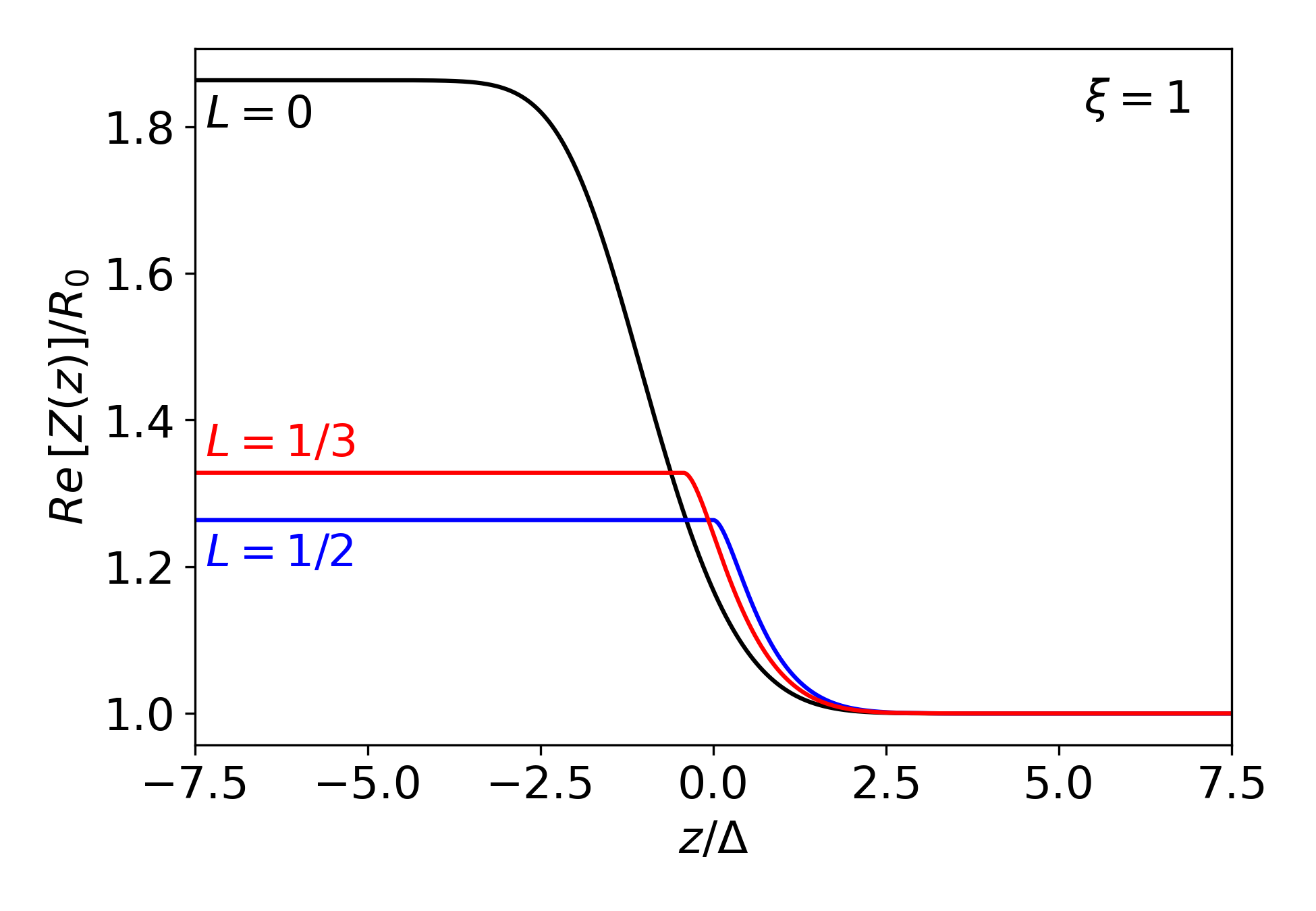}
    \caption{Numerically integrated spatial profiles of the surface impedance $Z(z)$ across the rough transition layer ($z \in [-7.5\Delta, +7.5\Delta]$) at $\xi = 1$ for different depolarization factors.}
    \label{fig:Znum}
\end{figure}

For numerical implementation, the computational domain was restricted to a total thickness of $15\Delta$ spanning $z \in [-7.5\Delta, +7.5\Delta]$, with the bulk boundary condition $Z(z = +7.5\Delta) = Z_{0}$ imposed on the metal side.
Solving the resulting one-dimensional boundary-value problem yields the spatial impedance profile $Z(z)$ across the rough transition layer.
We verified that the real part $\operatorname{Re}[Z(z)]$ converges to a constant plateau on the air side ($z < 0$), and the effective surface resistance was extracted at the outer boundary as $R_{s} = \operatorname{Re}[Z(z = -7.5\Delta)]$.
Representative impedance profiles $Z(z)$ at $\xi = 1$ are shown in Fig.~\ref{fig:Znum}.

To verify numerical accuracy and minimize discretization uncertainty, the Riccati equation was solved independently using both a Python ordinary differential equation solver and a one-dimensional finite-element implementation in COMSOL Multiphysics~\cite{comsol}.
Across a parameter sweep spanning $\xi \in [10^{-2}, 10^{2}]$, the relative discrepancy in the resulting roughness correction factor $K$ between the two solvers remained below $10^{-2}$ over the entire range, and below $10^{-4}$ in the regime $\xi < 1$.

\begin{figure}[t]
    \centering
    \includegraphics[width=\linewidth]{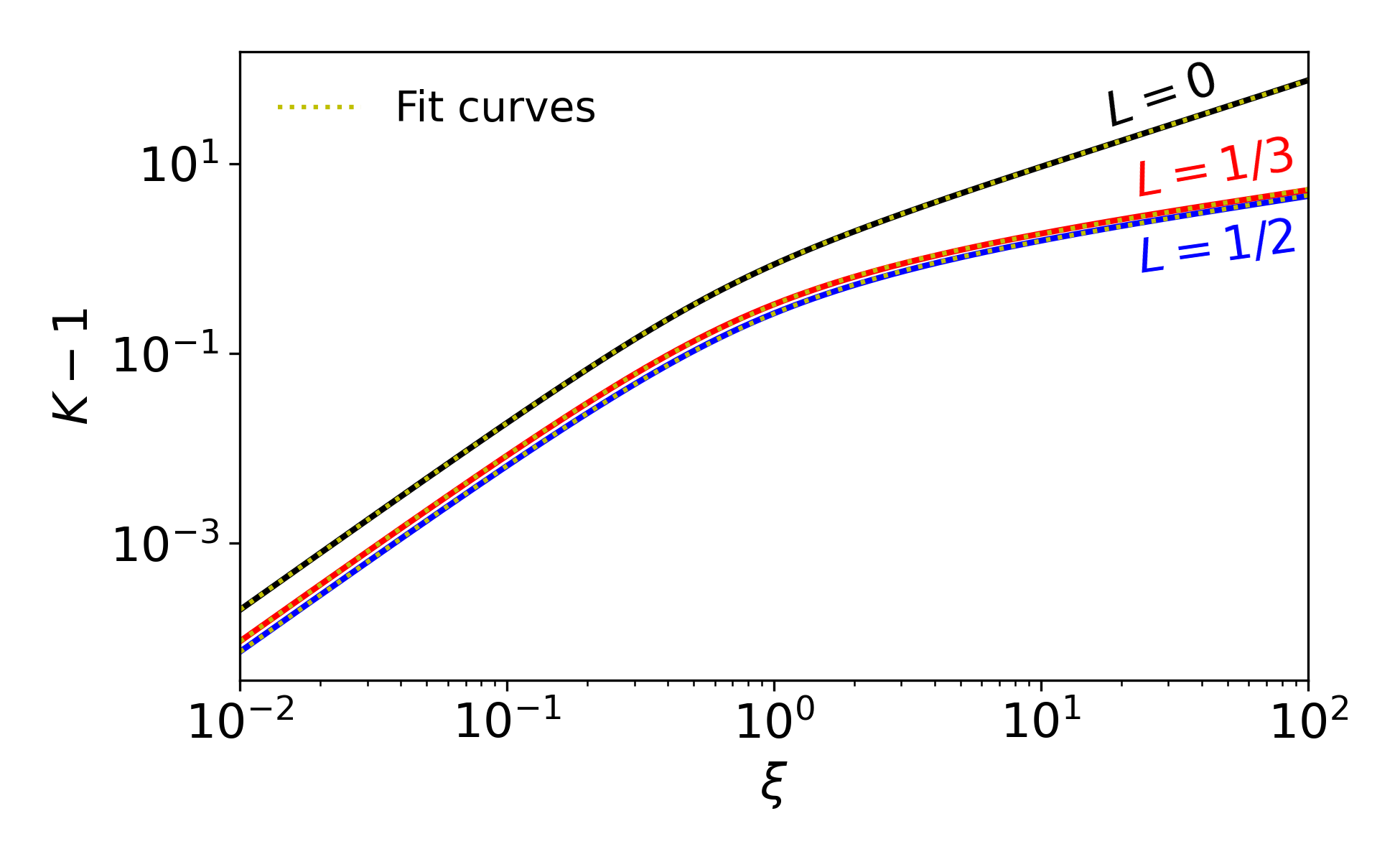}
    \caption{Excess roughness loss factor $K - 1$ as a function of normalized surface roughness on a logarithmic scale for different depolarization factors.
    Solid lines show the results from numerical integration of the Riccati equation, while the overlaid yellow dotted curves represent the analytical blending fits given by Eq.~\eqref{eq:Ks}.}
    \label{fig:Kfit}
\end{figure}

From the numerically computed values of $R_{s}$, the roughness correction factor $K = R_{s}/R_{0}$ was evaluated, revealing distinct power-law scaling regimes for $K - 1$ at small and large $\xi$.
To capture this crossover smoothly across all regimes, the numerical results were parameterized using the generalized mean of two power-law terms given in Eq.~\eqref{eq:Ks}, which closely reproduces $K - 1$ over multiple decades on a logarithmic scale.
A direct comparison between the numerically integrated value and the analytical blending fit is presented in Fig.~\ref{fig:Kfit}.

\section{\label{apdx:resonator}Dielectric-Loaded Resonator}

The resonator employed in this study is a sapphire-loaded cylindrical cavity of inner radius $b$ and height $d$, housing a coaxial sapphire rod of radius $a$ and relative permittivity $\varepsilon_r$.
The non-vanishing electric and magnetic field components of the $\mathrm{TE}_{011}$ mode are given analytically by
\begin{equation}
\begin{split}
    E_{\phi}(r, z) &=
    \begin{cases}
        -i A \frac{\omega \mu_{0}}{\zeta_{1}} J_{1}(\zeta_{1} r) \sin(\pi z / d), & 0 \leq r < a, \\
        i B \frac{\omega \mu_{0}}{\zeta_{2}} F_{1}(\zeta_{2} r) \sin(\pi z / d), & a \leq r \leq b,
    \end{cases} \\
    H_{r}(r, z) &=
    \begin{cases}
        -A \frac{\pi}{\zeta_{1} d} J_{1}(\zeta_{1} r) \cos(\pi z / d), & 0 \leq r < a, \\
        B \frac{\pi}{\zeta_{2} d} F_{1}(\zeta_{2} r) \cos(\pi z / d), & a \leq r \leq b,
    \end{cases} \\
    H_{z}(r, z) &=
    \begin{cases}
        A J_{0}(\zeta_{1} r) \sin(\pi z / d), & 0 \leq r < a, \\
        B F_{0}(\zeta_{2} r) \sin(\pi z / d), & a \leq r \leq b,
    \end{cases}
\end{split}
\end{equation}
where $E_{\phi}$ is the azimuthal electric field, $H_{r}$ and $H_{z}$ are the radial and axial magnetic field components, $A$ and $B$ are mode amplitude constants, $k_0 = \omega/c$ is the free-space wavenumber, $\zeta_1^2 = k_0^2 \varepsilon_r - (\pi/d)^2$, $\zeta_2^2 = (\pi/d)^2 - k_0^2$, and
\begin{equation}
\begin{split}
    F_{0}(\zeta_{2} r) &= I_{0}(\zeta_{2} r) + K_{0}(\zeta_{2} r) \frac{I_{1}(\zeta_{2} b)}{K_{1}(\zeta_{2} b)}, \\
    F_1(\zeta_2 r) &= -I_1(\zeta_2 r) + K_1(\zeta_2 r)\frac{I_1(\zeta_2 b)}{K_1(\zeta_2 b)},
\end{split}
\end{equation}
with $J_{0,1}$ denoting the Bessel functions of the first kind and $I_{0,1}, K_{0,1}$ denoting the modified Bessel functions of the first and second kinds, respectively.

The relative amplitude of the fields inside and outside the sapphire rod is fixed by the electromagnetic boundary conditions at the dielectric--vacuum interface ($r = a$).
Enforcing the continuity of the radial magnetic field $H_{r}(a^-, z) = H_{r}(a^+, z)$ across the non-magnetic interface yields
\begin{equation}
    \frac{B}{A} = -\frac{\zeta_2}{\zeta_1} \frac{J_1(\zeta_1 a)}{F_1(\zeta_2 a)}.
\end{equation}
Together with the continuity of the axial magnetic field $H_z$ at $r = a$, this condition determines the characteristic eigenvalue equation for the resonant frequency $\omega$.

At the end-plates ($z = 0$ and $z = d$), the radial magnetic field $H_r$ induces purely azimuthal surface currents that dominate the metallic conductor losses; a representative simulated magnetic flux density profile on the end-plate surface is shown in Fig.~\ref{fig:resonator}.
In the experimental cavity, two coupling holes machined into the sidewall to accommodate the antennas break cylindrical symmetry and perturb the analytical field distribution.

Defining the radial integrals across the sapphire ($0 \leq r < a$) and vacuum ($a \leq r \leq b$) regions,
\begin{equation}
\begin{split}
    \mathcal{I}_{1} &= \int_{0}^{a} r J_{1}^{2}(\zeta_{1} r)\,dr, \\
    \mathcal{K}_{1} &= \int_{a}^{b} r F_{1}^{2}(\zeta_{2} r)\,dr,
\end{split}
\end{equation}
the electric energy filling factor of the sapphire dielectric is given by
\begin{equation}
    p_{\mathrm{diel}} = \frac{\int_{V_{\mathrm{diel}}} \mathbf{E}\cdot\mathbf{D}^{*}\,dV}{\int_{V} \mathbf{E}\cdot\mathbf{D}^{*}\,dV} = \left[ 1 + \frac{1}{\varepsilon_{r}} \frac{J_{1}^{2}(\zeta_{1} a)}{F_{1}^{2}(\zeta_{2} a)} \frac{\mathcal{K}_{1}}{\mathcal{I}_{1}} \right]^{-1},
\end{equation}
while the vacuum filling factor is $p_{\mathrm{vac}} = 1 - p_{\mathrm{diel}}$.

Using the equality of time-averaged stored electric and magnetic energies in a resonant mode, $\mu_0 \int_V |\mathbf{H}|^2\,dV = \int_V \mathbf{E}\cdot\mathbf{D}^{*}\,dV$, the geometric factors $G_i = \mu_0 \omega \int_V |\mathbf{H}|^2\,dV / \int_{S_i} |\mathbf{H}|^2\,dS_i$ for a single end-plate ($z = 0$ or $z = d$) and for the cylindrical sidewall ($r = b$) evaluate to
\begin{align}
    G_{\mathrm{end}} &= \frac{Z_{\mathrm{vac}}}{2} \frac{k_{0}^{3} d^{3}}{\pi^{2}} \left( \frac{p_{\mathrm{diel}}}{\varepsilon_{r}} + p_{\mathrm{vac}} \right)^{-1}, \\
    G_{\mathrm{wall}} &= \frac{Z_{\mathrm{vac}} k_{0}^{3}}{b \, \zeta_{2}^{2} F_{0}^{2}(\zeta_{2} b)} \left[ \varepsilon_{r} \frac{F_{1}^{2}(\zeta_{2} a)}{J_{1}^{2}(\zeta_{1} a)} \mathcal{I}_{1} + \mathcal{K}_{1} \right],
\end{align}
where $Z_{\mathrm{vac}} = \sqrt{\mu_{0}/\varepsilon_{0}}$ is the free-space wave impedance, and $G_{\mathrm{cap}} = G_{\mathrm{end}} / 2$.

\bibliography{main}

\end{document}